\documentclass[conference]{IEEEtran}%

\usepackage[table,dvipsnames]{xcolor}
\usepackage{xspace}
\usepackage{listings}
\usepackage{bm}
\usepackage{array}
\usepackage{longtable}
\usepackage{multirow}
\usepackage{array}
\usepackage{newfloat}
\DeclareFloatingEnvironment[fileext=lol,listname={List of Listings},name=Listing,placement=hbtp]{listing}
\usepackage{makecell}
\usepackage{xspace}
\usepackage{tcolorbox}
\tcbuselibrary{breakable}
\usepackage{pifont}%
\usepackage{booktabs}
\usepackage{url}
\usepackage{amsmath}
\usepackage{subfig}
\usepackage{textcomp}
\usepackage{fancyvrb}%
\usepackage{graphicx}
\usepackage{sidecap}
\usepackage{multicol}
\usepackage{subcaption}
\usepackage{caption}
\usepackage{tikz}
\usepackage{algorithm}
\usepackage{algpseudocode}
\usepackage{cleveref}
\usepackage{tcolorbox}
\usepackage[utf8]{inputenc}
\usepackage[T1]{fontenc}
\usepackage{wrapfig}
\usepackage[framemethod=TikZ]{mdframed}
\usepackage{needspace}
\usepackage{amssymb}
\usetikzlibrary{shapes.geometric, arrows, positioning}
\usepackage{microtype}
\usepackage{eso-pic}
\DisableLigatures{encoding = *, family = *}

\newcommand{\lx} [1]{#1}
\newcommand{\new} [1]{#1}
\newcommand{\gptfive}{\textsc{GPT-5.1}\xspace}
\newcommand{\gemini}{\textsc{Gemini-3.1-pro}\xspace}
\newcommand{\gemininew}{\textsc{Gemini-3.1-pro}\xspace}
\newcommand{\claude}{\textsc{Claude-4.5-opus}\xspace}
\newcommand{\gptsmall}{\textsc{GPT-oss-120b}\xspace}
\newcommand{\projectnum}{184\xspace}
\newcommand{\singleAPI}{96\xspace}
\newcommand{\multiAPI}{88\xspace}
\newcommand{\tool}{\textsc{VMSpot}\xspace}
\newcommand{\map}{0.90\xspace}

\newcommand{\mapMulti}{0.81\xspace}

\newcommand{\totalAPI}{627\xspace}
\newcommand{\codefont}[1]{\small{\texttt{#1}}\normalsize}
\definecolor{vulnbg}{RGB}{254,249,243}
\definecolor{vulntitle}{RGB}{180,70,70}
\definecolor{fixbg}{RGB}{243,253,248}
\definecolor{fixtitle}{RGB}{70,140,100}
\tcbuselibrary{skins,breakable,raster}
\definecolor{findingbg}{RGB}
{255,255,255}
\newcounter{findingcounter}
\newmdenv[
  backgroundcolor=findingbg,
  linecolor=black,
  linewidth=0.4pt,
  innerleftmargin=1mm,
  innerrightmargin=1mm,
  skipabove=0.4\baselineskip,
  skipbelow=0pt,
]{findingframe}
\newcommand{\finding}[2][]{%
\par\Needspace{3.5\baselineskip}%
\refstepcounter{findingcounter}%
\if\relax\detokenize{#1}\relax\else\label{#1}\fi
\begin{findingframe}
\textbf{Finding \thefindingcounter:} \emph{#2}
\end{findingframe}
}
\newcommand{\findingref}[1]{Finding~\ref{#1}}
\newcommand{\findingsref}[2]{Findings~\ref{#1} and~\ref{#2}}

\begin{document}
\AddToShipoutPictureBG*{\AtPageLowerLeft{\raisebox{0.25in}{\makebox[\paperwidth]{\parbox[b]{\textwidth}{\footnotesize\centering
\copyright~2027 IEEE. Personal use of this material is permitted. Permission from IEEE must be obtained for all other uses, in any current or future media, including reprinting/republishing this material for advertising or promotional purposes, creating new collective works, for resale or redistribution to servers or lists, or reuse of any copyrighted component of this work in other works.}}}}}
\title{LLM-Based High-Precision Detection of Vulnerable Method APIs in Third-Party Libraries}

\author{
\IEEEauthorblockN{Geng Li\textsuperscript{$\star$,1}, Wang Lingxiang\textsuperscript{$\star$,2}, Raymond Lin\textsuperscript{3}, Na Meng\textsuperscript{3}, Ying Zhang\textsuperscript{1}}
\IEEEauthorblockA{\textsuperscript{1}Computer Science Department, Wake Forest University, Winston-Salem, NC, USA\\
\textsuperscript{2}Unaffiliated, Sunnyvale, CA, USA\\
\textsuperscript{3}Computer Science Department, Virginia Tech, Blacksburg, VA, USA\\
\textsuperscript{1}\{lig25, ying.zhang\}@wfu.edu, \textsuperscript{2}{Lingxiang.Wang.2016@gmail.com}, \textsuperscript{3}\{raymondlin26, nm8247\} @vt.edu}%
\thanks{$\star$\, Co-first authors who contributed equally to this.}
}

\IEEEoverridecommandlockouts
\makeatletter\def\@IEEEpubidpullup{6.5\baselineskip}\makeatother

\maketitle

\begin{abstract}
As modern Java applications increasingly depend on open-source libraries, vulnerable method APIs (VMs) in third-party components have become critical attack vectors in the software supply chain, enabling adversaries to compromise downstream applications.
Many software composition analysis tools rely on pre-specified \new{VM specifications} derived from \new{vulnerability-fixing commits (VFCs)} or CVE descriptions\new{.} 
However, existing VM specifications are often inaccurate: they either over-approximate by treating all methods modified or removed as vulnerable, or under-approximate \new{by relying on sparse CVE descriptions} and thus miss truly vulnerable methods.

To address that limitation, we conduct an empirical study of \totalAPI VMs across \projectnum libraries by systematically analyzing CVE descriptions and their corresponding \new{VFCs}. \new{Our findings show that (1) CVE descriptions rarely localize VMs: only 10\% name both the vulnerable class and method, and 73\% give no location at all; and (2) VFCs are noisy: only 15\% of the methods they edit are vulnerable, so treating every edited method as a VM yields false positives.}
Building on these observations, we created \tool, a novel framework powered by the large language model (LLM) \gptsmall, \new{to localize VMs given a CVE description and its VFC: it reconstructs method-level entities from the VFC and ranks them conditioned on the CVE description.}
\new{On the \projectnum-entry dataset, \tool achieves 0.86 MAP and 0.89 MRR, outperforming all prompt-based baselines and the Codex coding agent, and it reaches 0.91 MAP and 0.93 MRR on a temporal holdout of 30 CVE entries disclosed after the evaluated LLMs' training cutoffs. Across four LLM backbones, the open-source \gptsmall performs comparably to closed-source models.}
\tool bridges the information gap in vulnerability databases, and helps improve the accuracy of \new{VM identification}.

\end{abstract}


\IEEEpeerreviewmaketitle

\section{Introduction}

\begin{figure}[hbtp]
    \centering 
    \includegraphics[width=.9\linewidth]{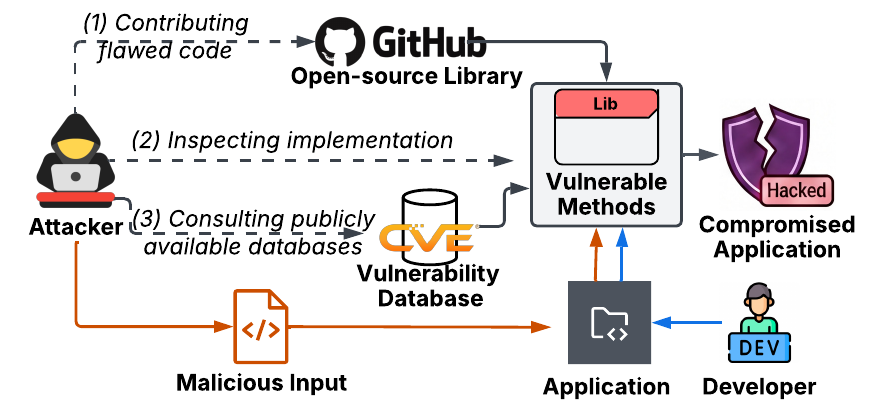}
    \caption{The threat model of  supply  chain attacks}
    \vspace{-1.0em}
    \label{fig:threat-model}
\end{figure}

Java software applications directly or indirectly depend on hundreds of open-source third-party libraries (Libs). Attackers can exploit publicly disclosed vulnerabilities in these dependencies, specifically through \textbf{vulnerable method APIs (VMs)}~\cite{tan2021patchscout}, to compromise downstream applications (Apps). Such attacks are known as \textit{software supply chain attacks}.
As illustrated in Fig.~\ref{fig:threat-model}, attackers can introduce or discover exploitable vulnerabilities in Libs through (1) contributing flawed code to open-source projects, (2) inspecting library implementation, or (3) consulting publicly available vulnerability databases like CVE and the National
Vulnerability Database (NVD)~\cite{Zhang2025, mu2018understanding}.
By crafting malicious inputs and propagating them from Apps to VMs, attackers can compromise Apps as long as the underlying Libs accept such inputs. 
The Open Web Application Security Project (OWASP) ranked ``software supply chain failures'' as the third most critical security risk in 2025~\cite{a03-owasp-2025}. 

{Precisely specifying VMs in Java open-source Libs is a prerequisite for defending against such attacks, as existing software composition analysis (SCA) tools~\cite{eclipsesteady,vasanner,Li2021pdgraph,wu2023understanding,dependencychecker,npm-audit,snyk-dependency-check} rely on VMs to determine whether an App actually invokes a vulnerable method.} 
However, VM information is largely absent from existing vulnerability databases~\cite{mu2018understanding}. CVE and NVD entries typically describe vulnerabilities at the component or package level, %
without specifying which methods are vulnerable. Therefore, many SCA tools {fall back to coarse-grained version matching~\cite{dependencychecker, npm-audit}: they flag every App that depends on a vulnerable Lib version  
\new{no matter whether VMs are invoked, producing lots of false positives~\cite{the-scariest}.}

\new{Existing approaches identify VMs for known Java vulnerabilities 
by mining  CVE descriptions or vulnerability-fixing commits (VFCs). However, neither source provides sufficient information to accurately localize VMs.}
The tool of Wu et al.~\cite{wu2024LLMapi} infers VMs by extracting vulnerable class/function names from CVE descriptions, and matching them to source code. However, our empirical study shows that \new{only 10\% of CVE entries contain names of  both the vulnerable classes and methods
(Section~\ref{sec:empirical}), implying that such approaches can fail to locate many VMs and 
lead to high false-negative rates.}
\new{Some approaches mine VFCs and either rely on pattern-based rules~\cite{vasanner} to filter modified methods, or conservatively treat every edited method in a fixing commit as a VM~\cite{BigVul, nikitopoulos2021crossvul, wu2023understanding}.}
\lx{We argue, based on our empirical study (Section~\ref{sec:empirical}), that the majority of methods labeled this way are \new{non-vulnerable}; instead, they fix bugs, update tests, refactor code, or implement new features. Consequently, these approaches cause high false positives.}

\new{To overcome the limitations, in this paper, we first conducted an empirical study to characterize the VMs of \projectnum~CVE entries.}
Our empirical findings (Section~\ref{sec:empirical}) show that: (1) CVE descriptions capture vulnerability intent but rarely localize affected methods (only 10\% provide method-level detail), whereas (2) \new{83\% of Java CVE entries contain fixing commits}, while VFCs include candidate methods but are highly noisy (85\% of edited methods are non-vulnerable); \new{and (3) vulnerability evidence is often scattered across multiple diff hunks and related code entities, making it difficult to identify VMs by examining individual code changes in isolation}. Effective VM identification thus requires reconciling these complementary but imperfect signals.

Motivated by these observations, \new{we created \tool, which formulates VM identification as CVE-conditioned ranking over reconstructed method-level entities.} As shown in Fig.~\ref{fig:overview},  
\tool explores using an LLM (e.g., \gptsmall) to jointly reason over both sources when assessing whether a modified method is vulnerable. 
Given a CVE description and
its corresponding VFC, 
\tool extracts \new{and reconstructs} the set of modified program entities with their edit types, enclosing context, and security-relevant annotations (e.g., \texttt{@Deprecated}, \texttt{@PreAuthorize}). 
It then instructs the LLM to perform a three-stage analysis that mirrors how a security analyst triages a patch:
\begin{enumerate}
    \item[(i)] {Interpret the CVE description to identify the vulnerability 
    type, attack vector, and any explicitly named entities.} 
    \item [(ii)] 
    Analyze each edited entity against the CVE by reasoning about whether the observed edits are \textit{causally} related to the described vulnerability. 
    \item[(iii)] Rank VMs using a priority-based scheme that considers 1) whether the edited methods are explicitly named in the CVE and 2) whether their edit type and role in the commit indicate that they address the vulnerability.
\end{enumerate}

\begin{figure}[hbtp]
    \centering
    \includegraphics[width=\linewidth]{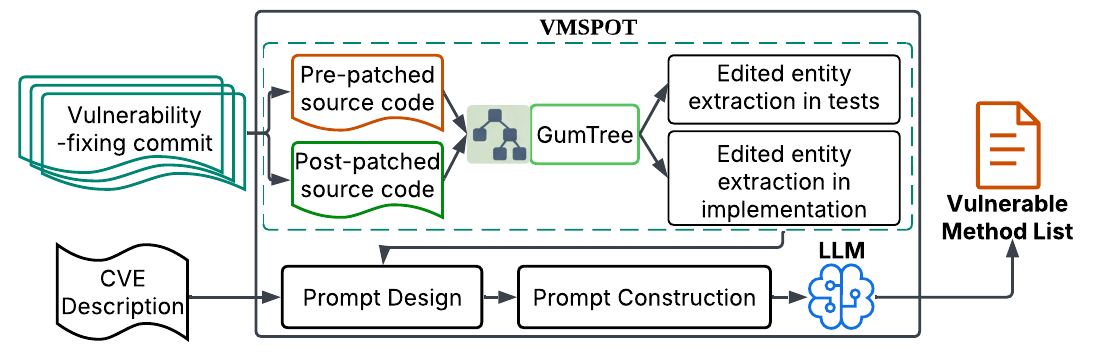}
    \caption{\tool takes in a CVE description and the corresponding vulnerability-fixing commit to suggest a ranked list of VMs}
    \label{fig:overview}
\end{figure}

\new{For evaluation, we curated a dataset of \totalAPI VMs across \projectnum CVE entries (\singleAPI single-VM and \multiAPI multi-VM entries) and measured Mean Average Precision (MAP), Mean Reciprocal Rank (MRR), and Recall@1. On the development dataset, \tool achieved overall MAP 0.86 and MRR 0.89, retrieving 158 of \totalAPI~VMs at rank 1. On a temporal holdout of 30 CVE entries (58 VMs) disclosed after the evaluated LLMs' training cutoffs, it achieved overall MAP 0.91 and MRR 0.93, retrieving 26 of 58 VMs at rank 1. \tool performed comparably when backed by \gptfive, \claude, or \gemini instead of \gptsmall, and an ablation over five variants showed that the full prompt gave the best overall MAP.}

To sum up, this paper makes the following contributions: 
\begin{itemize}
    \item %
    \new{We curated a manually labeled dataset of VMs from Java vulnerability fixes. Unlike prior datasets that label all edited methods or PoC-triggering methods as VMs, we define a VM as an edited method within a VFC that contains the vulnerable logic. Our empirical study reveals a CVE–VFC evidence gap: CVEs provide vulnerability intent but rarely precise localization, while VFCs provide candidate locations but are noisy.}
    
    \item\new{We created \tool, which formulates VM identification as CVE-conditioned ranking over reconstructed method-level entities. \tool reconstructs complete pre-fix and post-fix method context, as vulnerability evidence is fragmented across diff hunks. It aligns CVE intent with structural change evidence using empirically derived priorities, as most patch changes are non-vulnerable.}
  
     \item \new{We conduct a comprehensive evaluation across prompting strategies and four substantially different LLMs. Our prompt design outperforms all baseline prompting methods. \tool's performance stays consistent across the four backbones, suggesting that the benefit comes from the task formulation and structured evidence rather than a particular model.}

\end{itemize}

\section{Background and Motivation}
\label{sec:bg_and_motivation}

This section first clarifies the crucial terminology in our research, introduces a motivating example to explain why our research matters\new{,} and defines the threat model.

\subsection{Terminology}

In this work, we use \textbf{vulnerability-fixing commit (VFC)} to denote any program commit that developers submit for vulnerability repair. 
Such commits are often explicitly referenced in CVE descriptions, presenting the textual differences (i.e., commit diff hunks) between the pre-fix and post-fix versions.
A VFC may edit multiple program entities (i.e., classes, methods, and fields), but not all these entities cause  
the vulnerability. 
Actually, in many scenarios, only a small portion of the modified or removed method APIs are responsible. For simplicity, we
use \textbf{vulnerable methods (VMs)} to refer to these methods. 
Prior to the fix, calling a VM with  
malicious inputs can trigger the vulnerability; but after the fix, the same invocations no longer do so. 

\subsection{A Motivating Example}
We present a real-world example: commit 33ea007~\cite{commit-33ea007} from Spring Cloud Gateway~\cite{spring-cloud-gateway}, a framework for building API gateways that serve as the single entry point through which every client request is routed, transformed, and authorized.

{CVE-2025-41235~\cite{cve-2025-41235} discloses a validation flaw in this framework. Prior to the fix, the software blindly forwarded all \codefont{X-Forwarded-For} and \codefont{Forwarded} headers by default, without checking whether the IP addresses or proxies supplying these headers were trustworthy. This is dangerous because forwarded headers carry security-critical information (e.g., client IP, protocol, and host). Trusting them unconditionally enables IP spoofing and undermines downstream security mechanisms (e.g., IP-based access controls and rate limiting).

To fix the vulnerability, developers modified 19 Java files and six non-Java files (Fig.~\ref{fig:commit-folder}) to introduce a trusted-proxies model and enforce it when handling forwarded headers. Among these, four methods edited in four files implement the security-relevant change by validating client and proxy IPs against the trust model. The remaining edits support the fix, including three new Java files defining the trusted-proxy abstraction, four \codefont{Gateway*.java} files integrating it into gateway logic, and eight test files validating the repair.

\begin{figure}[hbtp]
    \centering
    \includegraphics[width=\linewidth]{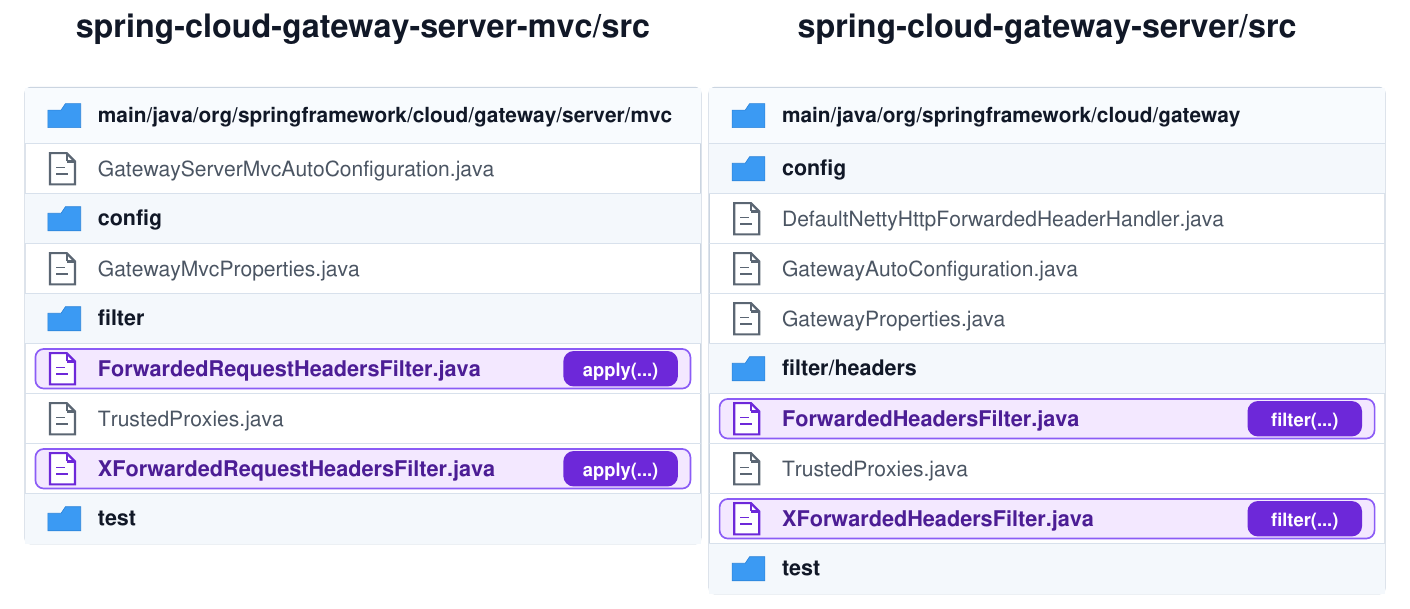}
    \caption{Vulnerability-fix commits of CVE-2025-41235}\label{fig:commit-folder}
\end{figure}

\lx{Although the VFC edits many entities, most are auxiliary (repair logic, configuration, tests, refactoring). Existing tools~\cite{BigVul, nikitopoulos2021crossvul, wu2023understanding} treat \emph{all} modified or removed methods as vulnerable, causing false positives and eroding the usefulness of reported supply-chain risks, while manual VM localization, which demands project-specific and security expertise, does not scale.}

\section{An Empirical Study of Vulnerable Methods}
\label{sec:empirical}
This section first introduces our methodology for curating a high-quality dataset of VMs (Section~\ref{sec:data}), and then describes our empirical analysis to characterize those VMs (Section~\ref{sec:data-analysis}). 
\subsection{Dataset Construction}
\label{sec:data}

\new{
We first construct a dataset of VMs in the Java ecosystem by analyzing CVE information and methods modified in VFCs. We introduce this dataset because our definition of a VM differs from those used in existing datasets~\cite{wu2024LLMapi, BigVul,vasanner}. We define a VM as an edited method in a VFC that contains the vulnerable logic, whereas prior datasets often label all edited methods or only PoV-triggering methods as VMs. Our annotations enable evaluation of whether an approach can distinguish vulnerability-bearing methods from other methods modified in VFCs.} 
We took two steps to create the VM dataset: CVE entry crawling and VM labeling.

\subsubsection{Vulnerability Entry Crawling} 
We focused on Java vulnerabilities and collected data from Snyk~\cite{snyk}, which maintains a comprehensive database of open-source vulnerabilities and supports category-based search (e.g., Maven | Java). Using a cutoff date of October 15, 2025, we crawled the first 50 pages of Maven-indexed results and obtained 322 CVE entries. 
\new{We first excluded 55 entries without a fix commit (267 remaining) and then 10 entries whose VFCs modified no Java method (257 remaining). Finally, we removed 73 duplicates and obtained a dataset of \projectnum~entries.}

For each retained entry,
we extract the vulnerability category, affected library version(s), the associated VFC, and vulnerability description. 
Because Snyk's descriptions are often less detailed than the official CVE entries~\cite{cve}, we crawled the corresponding CVE web pages to retrieve CVE descriptions.%

\subsubsection{Vulnerable Method Labeling}
\lx{To label VMs, two authors independently inspected the security-critical artifacts of each entry. Each author identified the methods in the VFC that are directly responsible for the vulnerability. The two authors then compared their results and resolved disagreements through discussion, and a third author adjudicated the remaining cases. The central challenge is applying \textbf{consistent and correct domain knowledge} across annotators, which we address with a structured, category-driven strategy. First, we cluster entries by CWE category, since related CWEs share root causes and attack vectors, letting annotators reason about similar vulnerabilities from shared context. Second, for each category three authors draft and refine a concise vulnerability summary (the rightmost column of Table~\ref{tab:cwe-p1-p5}) describing the VMs typical of that category. To further guide annotation, we adopt the fix-pattern taxonomy of VAScanner~\cite{vasanner}: \textbf{P1 (\textit{Checker})} adds or strengthens validity checks, \textbf{P2 (\textit{Filter})} discards unsafe inputs, \textbf{P3 (\textit{Configuration})} hardens default or security-relevant settings, \textbf{P4 (\textit{Enhancer})} introduces security-enhancing operations, and \textbf{P5 (\textit{Assistance})} edits auxiliary methods that support the fix. Guided by the category summary and these patterns, \new{we label a method} vulnerable when (1) it materially contributes to the vulnerability and (2) the patch reflects the remediation intent; multiple methods are labeled jointly when data or control dependencies make their combined behavior match the category's vulnerable behavior.}

\lx{To assess reliability, we cross-validated the labels using \textit{Inter-Annotator Agreement (IAA)} at the project level and \textit{Cohen’s Kappa ($\kappa$)} at the method level. Across the 184 entries, the annotators agreed on 143 projects (41 discrepancies), an IAA of 78\%; among the 4,274 edited methods, they agreed on 539 vulnerable and 3,554 non-vulnerable labels, giving $\kappa = 0.83$, a strong agreement. After the remaining discrepancies are resolved, the final dataset comprises \projectnum projects, \singleAPI with a single VM and \multiAPI with multiple VMs.}

\begin{table*}[hbtp]
\caption{{CWE-level vulnerability descriptions and counts of P1\textemdash{}P5 fix patterns %
}}
\vspace{-0.6em}
\label{tab:cwe-p1-p5}
\begingroup
\scriptsize
\setlength{\tabcolsep}{3pt}
\resizebox{\textwidth}{!}{
\begin{tabular}{c|p{7cm}|c|ccccc|p{10cm}}
\toprule
\cellcolor[HTML]{FFFFFF} & \cellcolor[HTML]{FFFFFF} &
  \cellcolor[HTML]{FFFFFF} &
  \multicolumn{5}{c|}{\textbf{Fix Pattern}} & \cellcolor[HTML]{FFFFFF} \\ \cline{4-8}
\cellcolor[HTML]{FFFFFF} \textbf{\#} & \cellcolor[HTML]{FFFFFF}\textbf{CWE IDs} &
  \cellcolor[HTML]{FFFFFF}\shortstack{\textbf{CVE Entry}\\\textbf{Count}} &
  \textbf{P1} & \textbf{P2} & \textbf{P3} & \textbf{P4} & \textbf{P5} &
  \cellcolor[HTML]{FFFFFF}\textbf{\new{Vulnerable} Method API Description} \\ \toprule

\rowcolor[HTML]{FFFFFF} 1 & CWE-20, CWE-22, CWE-23, CWE-73, CWE-176, CWE-178, CWE-434, CWE-606, CWE-1284 & 17 & 27 & 5 & 3 & 0 & 21 & Improper validation of untrusted input before use in file-based operations, which can cause directory traversal and unrestricted file upload \\ \hline

\cellcolor[HTML]{FFFFFF} 2 & CWE-79, CWE-80, CWE-601, CWE-918 & 15 & 21 & 24 & 1 & 2 & 7 & Improper neutralization of user-controlled data before inclusion in web output or server-side requests, which can cause XSS, open redirect, and SSRF \\ \hline

\rowcolor[HTML]{FFFFFF} 3 & CWE-78, CWE-89, CWE-91, CWE-93, CWE-94, CWE-113, CWE-116, CWE-117, CWE-138, CWE-147, CWE-150, CWE-159, CWE-917, CWE-1336 & 25 & 22 & 38 & 29 & 2 & 31 & Improper neutralization of untrusted input before use in command/query interpreters, which can cause SQL, OS command, and code injection \\
\hline
\cellcolor[HTML]{FFFFFF} 4 & CWE-502, CWE-611 & 19 & 16 & 1 & 62 & 0 & 11 & Insecure deserialization or parsing of untrusted structured data (serialized objects, XML) with dangerous parser features enabled \\
\hline
\rowcolor[HTML]{FFFFFF} 5 & CWE-295, CWE-297, CWE-312, CWE-319, CWE-337, CWE-345, CWE-346, CWE-347, CWE-522 & 12 & 5 & 1 & 9 & 21 & 9 & Improper cryptographic implementation, including weak algorithms, insufficient verification, and insecure credential storage \\
\hline
\cellcolor[HTML]{FFFFFF} 6 & CWE-267, CWE-276, CWE-280, CWE-284, CWE-285, CWE-287, CWE-288, CWE-303, CWE-304, CWE-305, CWE-306, CWE-384, CWE-454, CWE-613, CWE-639, CWE-653, CWE-668, CWE-732, CWE-862, CWE-863, CWE-1393, CWE-402 & 35 & 34 & 4 & 15 & 2 & 13 & Improper access control, including missing authentication/authorization, insufficient session management, and incorrect permission assignment \\
\hline
\rowcolor[HTML]{FFFFFF} 7 & CWE-400, CWE-401, CWE-404, CWE-407, CWE-409, CWE-460, CWE-674, CWE-770, CWE-779, CWE-789, CWE-1333 & 28 & 83 & 2 & 23 & 5 & 118 & Improper resource management without limits, which can cause resource exhaustion, memory leaks, ReDoS, and uncontrolled recursion \\
\hline
\cellcolor[HTML]{FFFFFF} 8 & CWE-121, CWE-190, CWE-1325 & 3 & 4 & 0 & 12 & 0 & 25 & Improper memory allocation or size calculation, which can cause buffer overflow, stack overflow, and integer overflow \\
\hline
\rowcolor[HTML]{FFFFFF} 9 & CWE-200, CWE-201, CWE-203, CWE-204, CWE-208, CWE-209, CWE-212, CWE-497, CWE-532, CWE-538, CWE-552 & 20 & 14 & 20 & 1 & 8 & 1 & Improper handling of sensitive information in output, which can cause data leakage through error messages, logs, timing channels, and debug info \\
\hline
\cellcolor[HTML]{FFFFFF} 10 & CWE-15, CWE-427, CWE-441, CWE-470, CWE-1188, CWE-1287, CWE-1385 & 5 & 6 & 0 & 11 & 0 & 3 & Improper control of external references, including untrusted search paths, external configuration control, and insecure defaults \\
\hline
\rowcolor[HTML]{FFFFFF} 11 & CWE-352 & 3 & 2 & 0 & 2 & 0 & 0 & Missing verification of request authenticity, which can cause Cross-Site Request Forgery (CSRF) \\
\hline
\cellcolor[HTML]{FFFFFF} 12 & CWE-444 & 1 & 4 & 0 & 3 & 0 & 0 & Inconsistent HTTP request parsing between front-end and back-end servers, which can cause HTTP Request Smuggling \\
\hline
\rowcolor[HTML]{FFFFFF} 13 & CWE-362 & 1 & 0 & 0 & 0 & 2 & 0 & Improper thread synchronization of shared resource access, which can cause race conditions \\
\bottomrule
\end{tabular}
}
\endgroup
\end{table*}

\subsection{Characterization of VMs and Their Context}
\label{sec:data-analysis}
We study the dataset through two research questions (RQs): 

\begin{itemize}
    \item \textbf{RQ1:} \emph{How often do CVE vulnerability descriptions explicitly mention VMs?} This RQ examines the information gap between VMs explicitly identified in CVE descriptions and those actually responsible for vulnerabilities.
   A substantial gap would indicate a strong need for 
    automatic techniques that precisely locate VMs. 
    \item \textbf{RQ2:} \emph{How often are VMs co-changed with non-vulnerable methods in VFCs?} This RQ evaluates the assumption made by existing tools~\cite{BigVul, nikitopoulos2021crossvul, wu2023understanding}:  \emph{all methods modified or removed by a VFC should be treated as vulnerable}. Frequent co-changes would invalidate this assumption, implying 
    inflated false-positive rates of these tools. 
\end{itemize}

\subsubsection{The Presence of VMs in CVE Descriptions (RQ1)}
As shown in Table~\ref{tab:cve_description_categories},
only 18 entries provide sufficiently precise information by specifying both the class and method names of VMs. 
An additional 21 entries contain partial information, mentioning only method names (3 entries), class names (10 entries), file names (7 entries), or package names (1 entry).
While such information can help narrow manual VM localization, it reduces the search space to a coarse-grained package-level scope, which is insufficient for precise VM identification.
Another 11 entries offer only indirect clues,
such as references to related annotations or fields.
Although these hints may suggest where vulnerabilities reside, they are often ambiguous or insufficient for reliably identifying VMs.
Notably, the vast majority of CVE descriptions, 134 entries, mention nothing about the VM names or locations. This absence highlights a substantial gap between CVE descriptions and the actual methods responsible for vulnerabilities.

\finding[finding:cve-description-gap]{Among \projectnum CVE entries, only 10\% of entries (18/184) specify both class and method names of VMs; 17\% of entries offer only partial or indirect information; about 73\% of entries do not mention any VM names or locations.}

\subsubsection{The Co-changes between VMs and Non-vulnerable Methods (RQ2)} 
Among the \projectnum VFCs, we extracted a total of 4,274 edited methods. As shown in Table~\ref{tab:change-vf-correlation}, these include 1,162 added methods, 624 removed methods, 1,188 updated methods, 1 overridden method, and 1,299 edited test methods. Notice that we treated overridden methods separately from additions, as overriding modifies the inheritance structure of existing method(s). Test methods are analyzed separately, as they validate correctness rather than implement the fix.

\begin{table}[hbtp]
    \centering
    \caption{CVE description analysis}
    \label{tab:cve_description_categories}
    \vspace{-0.6em}
    \scriptsize
    \begin{tabular}{l|l|r}  
        \toprule
        \textbf{Information Category} & \textbf{Information Pattern} & \textbf{Count} \\
        \toprule
       {Full information} &\texttt{ClassName.methodName()} & 18 \\ \hline
       \multirow{4}{2cm}{Partial information} &
        \texttt{MethodName} & 3 \\
        &\texttt{ClassName} & 10 \\
        &\texttt{FileName} & 7 \\
        & \texttt{PackageName} & 1 \\ \hline
       \multirow{2}{2cm}{Indirect information} & \texttt{AnnotationName} & 5 \\        
       & \texttt{FieldName} & 6 \\   \hline  
       No low-level information & \texttt{N/A} & 134 \\
        \bottomrule
        \textbf{Total} & & \textbf{184} \\
        \bottomrule
    \end{tabular}
\end{table}

Overall, 58\% of the edited methods are newly added or test methods, which neither trigger vulnerabilities nor directly contribute to vulnerability identification. In contrast, 
45\% of updated methods and 15\% of removed methods are VMs; only 15\% of all edited methods across VFCs are vulnerable. This implies that VMs are frequently co-changed with non-vulnerable methods, 
making it unreliable to assume \emph{all} methods edited in VFCs are vulnerable. Thus, existing SCA tools that rely on this assumption are likely to over-approximate VMs.
\begin{table}[hbtp]
\scriptsize
    \centering
    \caption{VM distribution among differently edited methods
    }
    \vspace{-0.6em}
    \label{tab:change-vf-correlation}
    \begin{tabular}{p{2cm}rrr}
    \hline
    \textbf{Edited Type} & \textbf{\# of Methods} & \textbf{\# of VMs} & \textbf{VM Percentage (\%)} \\
    \hline  
    Method addition & 1,162 & 0 & 0 \\
    Method removal & 624 & 95 & 15 \\
    Method update & 1,188 & 531 & 45 \\
    Method override & 1 & 1 & 100\\ \hline
    Test method edits & 1,299 & 0 & 0 \\
    \bottomrule
    \textbf{Total} & \textbf{4,274} & \textbf{627} & \textbf{15} \\
    \bottomrule
    \end{tabular}
\end{table}

\finding[finding:vfc-cochanges]{Among the 4,274 methods edited by \projectnum VFCs, only 15\% of methods are vulnerable, covering (1) 45\% of updated methods, (2) 15\% of removed methods, and (3) all overridden methods. Up to 85\% of the edited methods in VFCs are not vulnerable.}

\section{\tool: LLM-Based VM Identification}
\label{sec:vmspot}

\subsection{Overview} 
\lx{\tool is an LLM-based framework that identifies vulnerable method APIs (VMs) by framing the task as a CVE-conditioned ranking over the entities edited in a vulnerability-fixing commit (VFC). Guided by our empirical findings, it operates in two stages. First, it transforms the commit diff into a structured set of method-level entities (\textit{added, removed, modified}), separating production from test code and preserving pre- and post-fix bodies to focus on security-relevant changes (\findingref{finding:vfc-cochanges}). Second, it has the LLM jointly interpret the CVE description and each candidate's change context, promoting edits consistent with the vulnerability while downweighting testing, refactoring, or co-modified changes (\findingsref{finding:cve-description-gap}{finding:vfc-cochanges}).}

\subsection{Method Boundary Reconstruction via Diff Canonicalization}

Line-based commit diff hunks (CDs) fragment code changes and obscure how vulnerable logic evolves at the method level. In version-control tools, a VFC is typically presented as a set of CDs against its parent revision, which lists edited files and marks changed line ranges as small hunks. As a result, a single method may be split into several disconnected snippets, making it difficult to accurately attribute changes to the methods that contain the vulnerability. To address this limitation, we restore the structural context of modified code via file comparison at the method and entity level.

\subsubsection{Constructing Code Entity Signatures from Paired File Snapshots}

\lx{From the VFC's commit metadata and diff, we collect the modified file paths and, for each, load two full-file snapshots: the parent commit (pre-fix) and the VFC (post-fix). A path is added, deleted, or modified depending on whether it appears only after, only before, or in both commits. This yields a paired representation $(S_{\mathit{pre}}, S_{\mathit{post}})$ per path, moving the analysis from line-based hunks to complete file pairs.}

\begin{algorithm}[hbtp]
\caption{Differential Analysis for Modified Files}
\label{alg:modified}
\begin{algorithmic}[1]
\scriptsize
\Require File $f$, Pre-fix Source $S_{pre}$, Post-fix Source $S_{post}$
\Ensure List of AST Changes $\mathcal{D}_{mod}$
\State $\mathcal{D}_{mod} \leftarrow \emptyset$
\State $T_{pre} \leftarrow$ ParseAST($S_{pre}$)
\State $T_{post} \leftarrow$ ParseAST($S_{post}$)
\State $Set_{pre} \leftarrow$ ExtractAllEntities($T_{pre}$)
\State $Set_{post} \leftarrow$ ExtractAllEntities($T_{post}$)
\State $Set_{add} \leftarrow Set_{post} \setminus Set_{pre}$ \Comment{\textbf{Signature-level \texttt{added}/\texttt{removed}}}
\ForAll{$e \in Set_{add}$}
     \State $\mathcal{D}_{mod}$.append(\{
         "path": $f$, 
         "symbol": $e.sig$, 
         "kind": $e.kind$, 
         "change\_type": "added", 
         "description": $e.code$
     \})
\EndFor
\State $Set_{del} \leftarrow Set_{pre} \setminus Set_{post}$
\ForAll{$e \in Set_{del}$}
     \State $\mathcal{D}_{mod}$.append(\{
         "path": $f$, 
         "symbol": $e.sig$, 
         "kind": $e.kind$, 
         "change\_type": "removed", 
         "description": $e.code$
     \})
\EndFor
\State $Set_{common} \leftarrow Set_{pre} \cap Set_{post}$ \Comment{\textbf{Interior \texttt{modified} via subtree alignment}}
\ForAll{$e \in Set_{common}$}
    \State $NodeMap \leftarrow$ MatchASTNodes($e_{pre}, e_{post}$)
    \State $Actions \leftarrow$ GetEditScript($NodeMap$)
    \If{$Actions \neq \emptyset$}
        \State $\mathcal{D}_{mod}$.append(\{
            "before\_path": $f$, 
            "after\_path": $f$, 
            "symbol": $e.sig$, 
            "kind": $e.kind$, 
            "change\_type": "modified", 
            "before\_fix": $e_{pre}.code$, 
            "after\_fix": $e_{post}.code$
        \})
    \EndIf
\EndFor
\State \Return $\mathcal{D}_{mod}$
\end{algorithmic}
\end{algorithm}

\lx{For each pair, Algorithm~\ref{alg:modified} parses both \new{pre-fix and after-fix snapshots} into abstract syntax trees (ASTs) and extracts the code entities (methods, constructors, fields, annotations, and imports) that form a coarse-grained structural context for LLM-based reasoning and VM identification. Inner classes and nested declarations are flattened, and each entity is represented by an \textbf{\emph{entity signature}}: its enclosing type context (e.g., class or interface), name, and, for methods and constructors, parameter types, which uniquely identifies the entity within and across versions. The resulting signature-keyed sets $Set_{\mathit{pre}}$ and $Set_{\mathit{post}}$ enable structure-aware comparison between the pre- and post-fix versions.}

\subsubsection{VM \new{Candidate} Collection}
We model code changes at the method level and analyze them in two stages: (1) identifying added and removed entities based on method signatures, and (2) detecting modifications by comparing method bodies.

\noindent\textbf{Method Removal.} 
\lx{From the signature-keyed sets $Set_{\mathit{pre}}$ and $Set_{\mathit{post}}$ (Algorithm~\ref{alg:modified}), set differences yield the \texttt{removed} entities (methods and fields deleted from removed files or modified regions) and the \texttt{added} entities (those introduced in new or modified files), each paired with its code snippet. We prioritize removals, since eliminating vulnerable logic is a common security-patch pattern (\textbf{P2: Filter}), yet preserve added entities, since newly introduced code often encodes the fix itself (\textbf{P1--P5}).}

\noindent\textbf{Method Update.} 
For entities that appear in both $Set_{\mathit{pre}}$ and $Set_{\mathit{post}}$, we compare their method bodies to detect updates. Specifically, we compute a syntactic edit script with tree-edit operations (e.g., \textit{insert}, \textit{delete}, \textit{update}, \textit{move}) using GumTree~\cite{DBLP:conf/icse/FalleriM24}.
Our approach records 
four kinds of updates: 
\lx{(1) \textit{Intra-method refactors} (\textbf{P1: Checker}, \textbf{P4: Enhancer}) are captured directly by AST differencing over the matched pair.
\textit{ (2) Method splits} (\textbf{P5: \new{Assistance}}) keep the original signature matched (a \texttt{Modified} record) while new helpers become \texttt{Added}. \textit{(3) Cross-file moves} decompose into a \texttt{Removed} entity at the source and an \texttt{Added} entity at the destination, which suffices because ranking operates over the full serialized path context.
\textit{(4) Def-use co-changes} (\textbf{P3: Configuration}) involve shared state such as fields or configuration variables. We locate the modified definition's use sites and include only the enclosing methods and constructors that reference it, preserving recall while limiting candidate expansion.}

Lastly, \findingref{finding:vfc-cochanges} shows that test file changes frequently co-occur with fixes but rarely contain the vulnerable method itself. Merging test and non-test edits into a single artifact would therefore dilute the candidate set presented to the LLM. 
Therefore, we partition extracted rows by file path into test and production code prior to LLM-based ranking.

\subsection{Prompt Design for VM Identification}

\lx{Guided by the observations in Section~\ref{sec:empirical}, the prompt (Fig.~\ref{fig:prompt_design}) aligns three signals for VM reasoning: the CVE description (the high-level vulnerability intent), the candidate methods grouped by edit type, and the code entities of the updated and removed methods. This lets the model reason about where the vulnerability resides and how it is introduced and resolved, which matters because most VMs are modified rather than newly introduced.}

\noindent\textbf{Context-Guided Reasoning.}
\lx{The CVE description specifies the expected root cause (e.g., missing validation or incorrect access control). Guided by \findingref{finding:vfc-cochanges} and the fix patterns in Table~\ref{tab:change-vf-correlation}, the prompt treats \texttt{Removed} and pre-\texttt{Modified} methods as primary candidates, since the vulnerable logic resides in pre-existing code that the fix alters or deletes; \texttt{Added} methods are read as remediation context rather than candidates, and test-file changes are used only as auxiliary signals of which production methods are exercised.}

\noindent\textbf{Hierarchical Evidence Ranking.}
\lx{We encode an explicit priority order (Figure~\ref{fig:prompt_design}) so the LLM follows the empirical evidence rather than weighing candidates implicitly. Since \findingref{finding:cve-description-gap} shows that many CVEs name the vulnerable API only partially or not at all, the order ranks first the APIs explicitly named in the CVE that also appear as \texttt{removed} or \texttt{modified} in the non-test diff, then named APIs corroborated by a \texttt{modified} test, and otherwise falls back to non-test \texttt{removed} or \texttt{modified} methods whose changes match the reported vulnerability type. Lower tiers preserve recall while limiting false positives: APIs named in the CVE but absent from the diff are kept as low-confidence candidates, \texttt{Added} methods rank lowest, and field, constant, or annotation changes serve only as explanatory context, never as standalone predictions.}
\definecolor{segTask}{RGB}{47,85,151}
\definecolor{segTaskBg}{RGB}{255,255,255}
\definecolor{segStep}{RGB}{70,130,100}
\definecolor{segStepBg}{RGB}{255,255,255}
\definecolor{segOut}{RGB}{170,105,45}
\definecolor{segOutBg}{RGB}{255,255,255}
\tcbset{
  promptseg/.style={
    enhanced, breakable=false,
    boxrule=0.7pt, arc=1.5pt,
    left=4pt, right=4pt, top=10pt, bottom=3pt,
    boxsep=0pt,
    fonttitle=\footnotesize\bfseries\ttfamily,
    fontupper=\footnotesize\fontfamily{zi4}\selectfont\linespread{0.95}\selectfont\raggedright,
    toptitle=1.5pt, bottomtitle=1.5pt,
    before skip=2pt, after skip=2pt,
    attach boxed title to top left={xshift=4pt, yshift=-\tcboxedtitleheight/2},
    boxed title style={boxrule=0pt, arc=1pt, left=4pt, right=4pt, top=1pt, bottom=1pt},
  },
}
\newcommand{\stepTag}[1]{\textcolor{black}{\textbf{#1}}}

\begin{figure}[t]
\centering
\begin{minipage}{\linewidth}
\begin{tcolorbox}[promptseg, colframe=segTask, colback=segTaskBg,
  colbacktitle=segTask, coltitle=white, title=Task specification]
\textbf{Role and Goal.} Act as a Java vulnerability analysis expert to identify VMs from a CVE description and its VFC code changes.\par 
\textbf{Inputs.} CVE description and AST-diff-extracted changes to methods, fields, and annotations.

\end{tcolorbox}

\begin{tcolorbox}[promptseg, colframe=segStep, colback=segStepBg,
  colbacktitle=segStep, coltitle=white, title=Analysis steps]
\stepTag{V1. Interpret the CVE.} Extract the attack vector, vulnerability type, and CWE.\par
\vspace{1.5pt}
\stepTag{V2. Analyze candidate VMs based on the entities' edit types.} Prioritize removed or modified methods as VM candidates, treat added methods as potential fixes, use field, constant, and annotation changes to explain vulnerabilities, and modified tests to corroborate CVE-named methods.\par
\vspace{1.5pt}
\stepTag{V3. Rank candidate VMs} by CVE references, code modifications, and test-call evidence, prioritizing CVE-named modified methods and ranking newly added methods last.
\end{tcolorbox}

\begin{tcolorbox}[promptseg, colframe=segOut, colback=segOutBg,
  colbacktitle=segOut, coltitle=white, title=Output format]
A JSON list of VMs ranked by priority, each represented by its fully qualified method signature (e.g., \texttt{package.Class.method(ParamType name, ..)}).
\end{tcolorbox}

\end{minipage}
\caption{Structure of the system prompt for identifying VMs from the CVE description and VFC metadata.}
\label{fig:prompt_design}
\end{figure}

\section{Evaluation}
\label{sec:results}
To evaluate the performance of \tool, our assessment seeks to address the following research questions:
\begin{enumerate}
   \item \textbf{RQ3:} How effectively does \tool perform in identifying VMs?
   \item \textbf{RQ4:} How well does \tool compare to different prompt baselines and general-purpose LLM-based coding agents?
\item \textbf{RQ5:} How does the analysis step in the prompt influence \tool's effectiveness?
\item \textbf{RQ6:} How does \tool's effectiveness vary across different LLMs?
\end{enumerate}

\subsection{Evaluation metrics.}

\noindent\textbf{Recall@$k$}: This metric measures the ground-truth VMs that appear in the top-$k$ recommendations. 
\begin{equation*}
    \text{Recall}@k =
\frac{\sum_{i=1}^{N} |\mathcal{R}_{i,k} \cap \mathcal{V}_i|}
{\sum_{i=1}^{N} |\mathcal{V}_i|},
\label{eq:recall_rate}
\end{equation*}

\new{where $\mathcal{V}_i$ is the set of ground-truth VMs for vulnerability entry $i$, and $\mathcal{R}_{i,k}$ is the set of VMs retrieved in its top-$k$ recommendations. We aggregate the retrieved and ground-truth VMs across all entries; entries with failed requests are retained with $\mathcal{R}_{i,k}=\varnothing$. A higher Recall@$k$ indicates greater coverage of ground-truth VMs.}

\noindent\textbf{Mean Average Precision (MAP)}: This metric evaluates both the precision and ranking quality of retrieved VMs. For a single query, Average Precision (AP) is computed by averaging the precision at each position where a relevant method is retrieved:
\begin{equation*}
     \text{AP} = \frac{1}{|\mathcal{V}|} \sum_{k=1}^{|\mathcal{R}|} P(k) \cdot \mathbb{1}(k);{} \text{MAP} = \frac{1}{N} \sum_{i=1}^{N} \text{AP}_i.
\end{equation*}
where $P(k)$ is the precision at rank $k$, and $\mathbb{1}(k) = 1$ if the VM at rank $k$ is relevant, and 0 otherwise. MAP is the mean of AP across all $N$ queries. A higher MAP indicates better ranking quality by rewarding models that place relevant VMs higher in the recommendation list.

\noindent\textbf{Mean Reciprocal Rank (MRR)}: This metric evaluates the position of the first relevant result in the ranked list. 
\begin{equation*}
    \text{MRR} = \frac{1}{N} \sum_{i=1}^{N} \frac{1}{\text{rank}_i}.
\end{equation*}
For each query $q_i$, $\text{rank}_i$ denotes the rank position of the first relevant VM. 
If no relevant API is retrieved, the score is 0. A higher MRR indicates earlier placement of relevant VMs.

\subsection{Experimental Settings}

\lx{We evaluate \tool with its default open-source backbone \gptsmall (MXFP4 quantization), deployed locally on an NVIDIA RTX PRO 6000 GPU with prompt caching disabled to avoid interference; \new{the combined input and output token limit is 131,072 tokens.} \new{We} compare it against three off-the-shelf reasoning LLMs,  \gptfive, \claude, and \gemini, accessed via their official APIs.}
\lx{To ensure a fair comparison, all models share a uniform configuration: the default temperature (these reasoning models either disallow or discourage changing it~\cite{openai_community_gpt5_temperature, google_gemini3_guide}) and output length, the highest thinking level, and web search disabled by default.}

\subsection{Dataset}
\label{sec:dataset}
\new{We evaluate \tool on two datasets. The \textbf{development dataset} consists of the \projectnum CVE entries and \totalAPI labeled VMs constructed in Section~\ref{sec:data}, including \singleAPI entries with a single VM and \multiAPI entries with multiple VMs. We use this set to derive the empirical findings in Section~\ref{sec:empirical} and develop \tool's candidate treatment and ranking prompts. }

\new{To assess the generalizability of the designed prompts while mitigating potential data leakage, we curate a separate \textbf{holdout dataset} of 30 CVE entries disclosed after June 2026. We annotate these entries following the same protocol as the development set, achieving an inter-annotator agreement of $\kappa = 0.87$. The holdout set contains 16 single-VM and 14 multi-VM entries, comprising 58 VMs in total. All entries were disclosed after the training-data cutoff dates of the evaluated LLMs, preventing their performance from benefiting from prior exposure to these vulnerabilities during pretraining.}

\subsection{\tool's Effectiveness on VM Identification}

\tool achieves MAP of 0.86 and MRR of 0.89 on \new{the} development dataset.
\tool exhibits lower recall in multi-VM cases than single-VM cases (Table~\ref{tab:eval_gptoss}).

\noindent\textbf{Effectiveness correlates with VFC complexity.}
Fig.~\ref{fig:function-change} shows the distribution of method changes per VFC, broken down by edit type (added, removed, modified).
In single-VM cases, the median number of edited methods is 3, compared with a mean of 22.9, driven by outlier commits with many added (10.6) and removed (8.5) methods. Despite this expanded search space, \tool maintains high precision with our prompt guidance.
Multi-VM commits are consistently larger than single-VM commits across all edit types, with 3.3 times more edited methods (median 10 vs. 3) and 4 times more added and modified methods (median 4 vs. 1).
Because the number of ground-truth VMs per commit is unknown, this larger and more heterogeneous search space makes VM identification harder, requiring the model to find multiple targets while filtering out many non-vulnerable changes.

\begin{figure*}[hbtp]
    \centering
\includegraphics[width=0.98\linewidth]{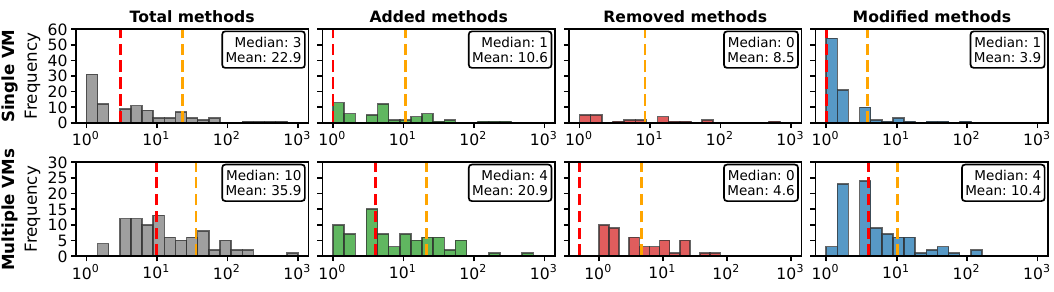}
    \vspace{-0.6em}
    \caption{Distribution of method changes per commit for single-VM and multiple-VM scenarios.}
    \label{fig:function-change}
\end{figure*}

\begin{figure}[hbtp]
    \centering
    \includegraphics[width=0.445\linewidth,clip,trim=0 0 453pt 0]{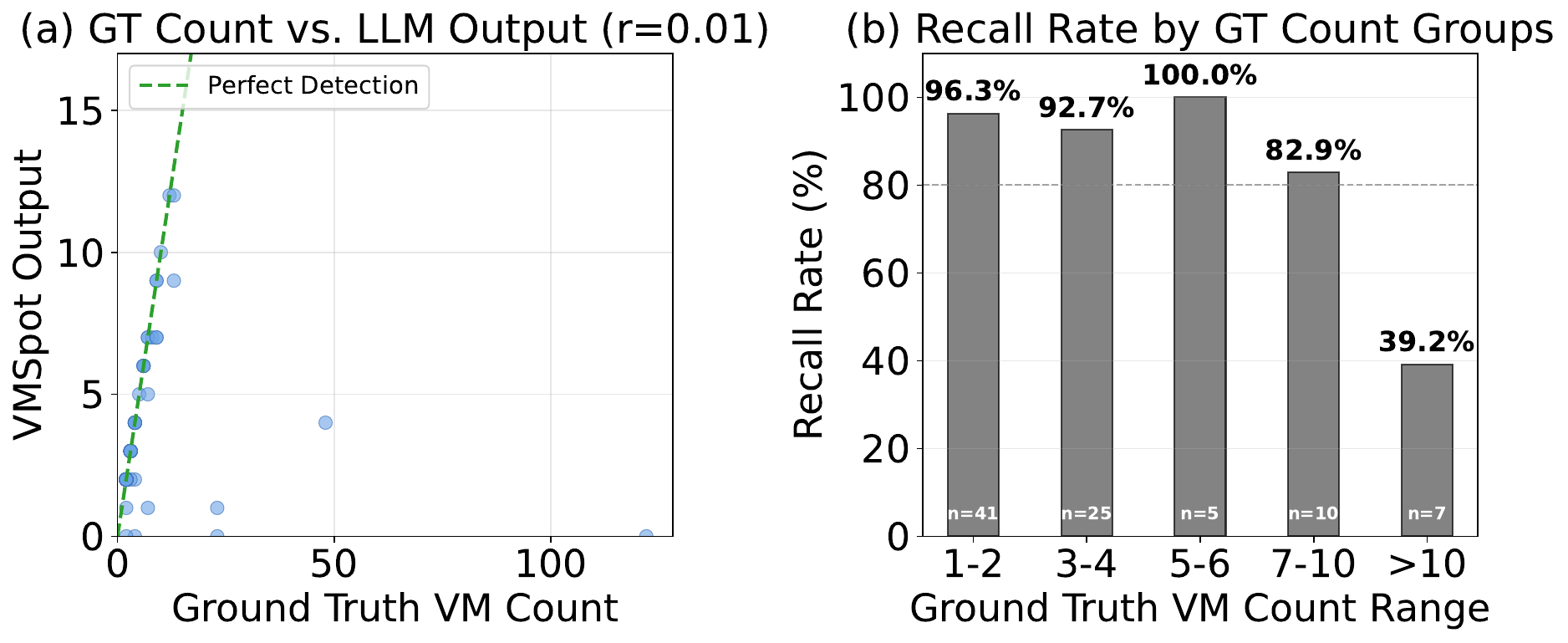}\hspace{0.01\linewidth}\includegraphics[width=0.445\linewidth]{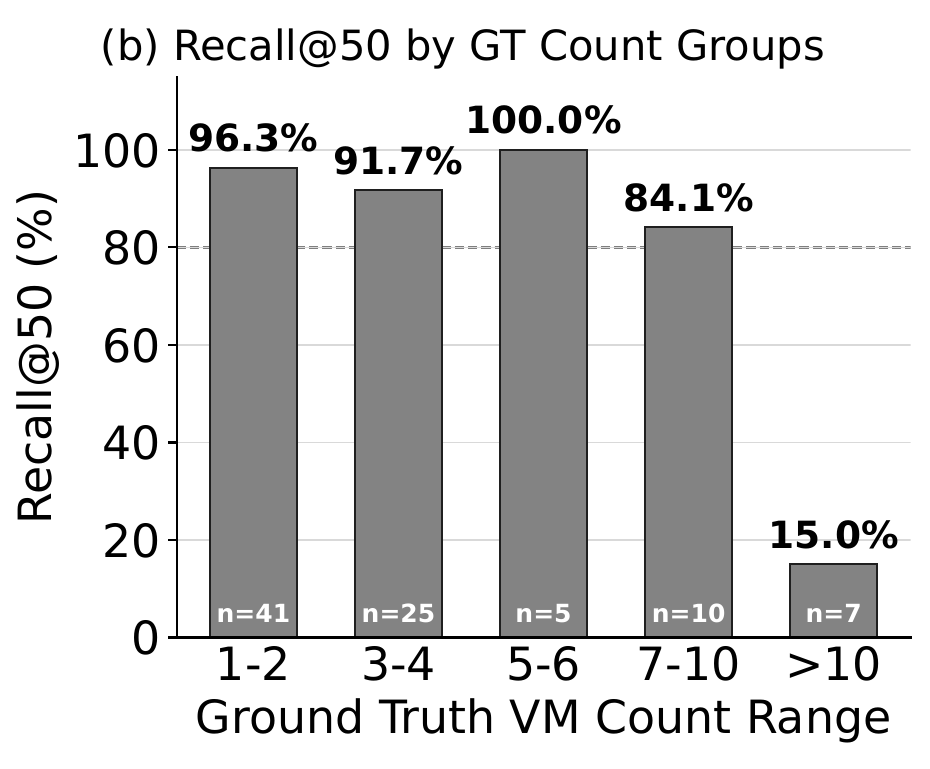}
    \caption{Effectiveness of \tool with respect to ground-truth VM counts per commit. Left (a): number of correctly identified VMs. Right (b): Recall@50 across VM count ranges.}
    \vspace{-0.6em}
    \label{fig:gptossGT}
\end{figure}

\noindent\textbf{Effectiveness correlates with the ground-truth VM count.} Fig.~\ref{fig:gptossGT} reveals that VMSpot's effectiveness degrades on commits with more than 10 ground-truth VMs, where Recall@50 drops to \new{15.0\%} (Fig.~\ref{fig:gptossGT}(b)).
The GT VM counts range from 2 to 122 among the 88 multiple-VM entries. 
\new{However, \tool's prediction coverage does not scale proportionally with the GT VM count (Pearson~\cite{benesty2009pearson} $r = 0.01$, $p = 0.90$).}
\new{This limitation is primarily driven by seven entries involving more than 10 VMs, where numerous near-identical methods challenge long-context LLM reasoning (Fig.~\ref{fig:gptossGT}(b)). }
These results suggest that LLMs tend to identify a small number of the most obvious VMs, while missing VMs when commits involve large changes or long contexts.
\lx{For example, CVE-2025-12194's VFC (the largest VFC in our dataset) applies the same missing-limit fix across 122 native-digest methods (e.g., \codefont{SHA224NativeDigest.update}); \tool recovers only 5 of these 122 VMs within its top-50 ranking (AP 0.02), surfacing a few salient digests while missing the long, near-identical tail.}

\noindent\new{\textbf{Effectiveness on the holdout dataset.} As shown in the holdout rows of Table~\ref{tab:eval_gptoss}, \tool achieves MAP of 0.91 and MRR of 0.93 on the holdout dataset, compared with 0.86 and 0.89 on the development dataset, suggesting that its empirically derived configuration generalizes beyond the development data. Its higher scores on the holdout dataset are primarily attributable to fewer VMs per fix (1.9 versus 3.4). Still, commits involving many vulnerable methods remain more challenging for \tool.}

\new{We manually inspected incorrect predictions on the holdout dataset and identified two main causes. (1)~\textit{Unstable ranking of tied candidates.} Our prompt does not specify how to order candidates with equal priorities, leaving their relative ranking to model reasoning and sampling randomness. (2)~\textit{Overthinking.} High reasoning effort sometimes leads the model to over-analyze a fix and make incorrect predictions.}

\finding[finding:tool-performance]{\tool achieves MAP and MRR of 0.86 and 0.89, respectively, for VM identification. It performs better on single-VM than multi-VM cases, with effectiveness degrading as candidate and VFC complexity increase. \new{\tool's prompt design generalizes to an unseen dataset, achieving comparable or higher performance.}}

\begin{table*}
\caption{Effectiveness comparison of different approaches for VM identification on \new{the development (Dev., 184 entries) and holdout (Hd., 30 entries) datasets. VMs per block (single/multiple/total): 96/531/627 for Dev. and 16/42/58 for Hd..}}
\vspace{-0.6em}
\label{tab:eval_gptoss}
\centering
\footnotesize
\setlength{\tabcolsep}{1.3pt}
\resizebox{\textwidth}{!}{%
\begin{tabular}{l|l|c|cccccc|cccccc|cccccc|cccc}
\toprule
\multirow{2}{*}{\textbf{Approach}} & \multirow{2}{*}{\textbf{Dataset}} & \multirow{2}{*}{\textbf{Suc}}
& \multicolumn{6}{c|}{\textbf{\new{Single VM}}}
& \multicolumn{6}{c|}{\textbf{\new{Multiple VMs}}}
& \multicolumn{6}{c|}{\textbf{\new{Total}}}
& \multicolumn{4}{c}{\textbf{Cost \& time}} \\
\cline{4-9}\cline{10-15}\cline{16-21}\cline{22-25}
& & & MAP & MRR & R@1 & R@5 & R@10 & R@50
& MAP & MRR & R@1 & R@5 & R@10 & R@50
& MAP & MRR & R@1 & R@5 & R@10 & R@50
& In-Tok & Out-Tok & Cost & Time(s) \\
\midrule
\multirow{2}{*}{CVE} & Dev. & 184 & .09 & .09 & .08 & .09 & .09 & .09 & .02 & .07 & .01 & .02 & .02 & .02 & .06 & .08 & .02 & .03 & .03 & .03 & 149K & 20K & 0 & 3.5 \\
 & Hd. & 30 & .22 & .22 & .19 & .25 & .25 & .25 & .21 & .36 & .12 & .17 & .17 & .17 & .22 & .28 & .14 & .19 & .19 & .19 & 13K & 128K & 0 & 27.8 \\
\midrule
\multirow{2}{*}{VFC} & Dev. & 183 & .47 & .47 & .43 & .53 & .53 & .53 & .41 & .56 & .08 & .24 & .29 & .45 & .44 & .51 & .14 & .28 & .33 & .46 & 1.01M & 34K & 0 & 5.4\\
 & Hd. & 30 & .60 & .60 & .50 & .75 & .75 & .75 & .68 & .72 & .19 & .71 & .86 & .86 & .64 & .66 & .28 & .72 & .83 & .83 & 138K & 75K & 0 & 18.2 \\
\midrule
\multirow{2}{*}{CVE+VFC} & Dev. & 183 & .56 & .56 & .49 & .66 & .66 & .66 & .57 & .72 & .11 & .32 & .37 & .44 & .57 & .64 & .17 & .37 & .41 & .48 & 1.05M & 32K & 0 & 5.7 \\
 & Hd. & 30 & .67 & .67 & .44 & .94 & .94 & .94 & .67 & .74 & .19 & .71 & .79 & .79 & .67 & .70 & .26 & .78 & .83 & .83 & 143K & 86K & 0 & 21.1 \\
\midrule
\multirow{2}{*}{\makecell{CVE+VFC+\\Websearch}} & Dev. & 168 & .54 & .54 & .50 & .58 & .58 & .58 & .48 & .66 & .10 & .25 & .27 & .29 & .51 & .59 & .16 & .30 & .32 & .33 & 2.59M & 61K & 0 & 47.4 \\
 & Hd. & 26 & .72 & .72 & .63 & .81 & .81 & .81 & .63 & .66 & .19 & .62 & .69 & .69 & .68 & .69 & .31 & .67 & .72 & .72 & 498K & 25K & 0 & 20.3 \\
\midrule
\multirow{2}{*}{Codex} & Dev. & 184 & .78 & .78 & .75 & .81 & .81 & .81 & .60 & .78 & .12 & .33 & .36 & .36 & .69 & .78 & .22 & .40 & .43 & .43 & 33.1M & 424K & 15.91 & 37.9 \\
 & Hd. & 30 & .84 & .84 & .75 & .94 & .94 & .94 & .69 & .81 & .24 & .69 & .69 & .69 & .77 & .83 & .38 & .76 & .76 & .76 & 2.49M & 53K & 1.15 & 41.8 \\
\midrule
\multirow{2}{*}{\new{VAScanner$^\dagger$}} & Dev. & 184 & .35 & 1.00 & - & - & - & - & .42 & 1.00 & - & - & - & - & .38 & 1.00 & - & - & - & - & - & - & 0 & - \\
 & Hd. & 30 & .29 & 1.00 & - & - & - & - & .32 & 1.00 & - & - & - & - & .30 & 1.00 & - & - & - & - & - & - & 0 & - \\
\midrule
\multirow{2}{*}{\textbf{\tool}} & Dev. & 182 & \textbf{.90} & \textbf{.90} & \textbf{.88} & \textbf{.94} & \textbf{.94} & \textbf{.94} & \textbf{.81} & \textbf{.88} & \textbf{.14} & \textbf{.43} & \textbf{.52} & \textbf{.55} & \textbf{.86} & \textbf{.89} & \textbf{.25} & \textbf{.51} & \textbf{.59} & \textbf{.61} & 2.44M & 31K & 0 & 21.6 \\
 & Hd. & 30 & \textbf{.91} & \textbf{.91} & \textbf{.81} & \textbf{1.00} & \textbf{1.00} & \textbf{1.00} & \textbf{.92} & \textbf{.95} & \textbf{.31} & \textbf{.95} & \textbf{.98} & \textbf{.98} & \textbf{.91} & \textbf{.93} & \textbf{.45} & \textbf{.97} & \textbf{.98} & \textbf{.98} & 232K & 64K & 0 & 18.3 \\
\bottomrule
\end{tabular}%
}
\par\vspace{1pt}
{\raggedright\scriptsize
\new{$^\dagger$Analytical result of VAScanner's all-patched policy applied to our ground truth (Section~\ref{sec:dataset}). MAP and MRR are computed as macro precision and recall, respectively~\cite{manning2008introduction,sokolova2009systematic}. Recall is 1 by definition, as all true VMs are patch-edited methods.}\par}
\end{table*}

\subsection{Effectiveness Comparison with Different Prompt Baselines and Code Agent}
\label{sec:baselines}

Direct comparison with Wu et al.'s tool~\cite{wu2024LLMapi} and VAScanner~\cite{vasanner} is infeasible for two reasons. First, the approaches adopt different definitions of vulnerable methods (VMs). Wu et al. define VMs as methods directly triggered by proof-of-concept (PoC) exploits, whereas we define VMs as patched methods in a VFC that implement the vulnerable logic\new{.} Second, neither repository provides the artifacts required for full reproduction.
Therefore, we compare our approach against (1) prompt-based baselines; (2) the state-of-the-art coding agent Codex~\cite{openai_codex} using a simple prompting strategy\new{;} and (3) VAScanner's published all-patched policy.

\begin{enumerate}
\item \lx{\textbf{CVE}: Provides the CVE description as input to identify VMs.}
\item \lx{\textbf{VFC}: Provides only VFC diff hunks as input to identify VMs without additional vulnerability context.}
\item \lx{\textbf{CVE + VFC}: Combines the CVE description with VFC diff hunks.}
\item \lx{\textbf{CVE + VFC + Web Search}: Adds web search to retrieve external evidence (e.g., PoCs and advisories) and evaluate agentic capabilities. Closed-source models use their built-in web search, whereas \gptsmall uses SearXNG~\cite{searxng} for search and Crawl4AI~\cite{crawl4ai} for page fetching via tool calling, capped at 30 iterations or when the context limit is reached.}
\item \lx{\textbf{Codex}: the VFC, code repository, and CVE description with no intermediate analysis steps; the \new{underlying model is GPT-5.1-Codex-Max.}}
\item \textbf{VAScanner:} We evaluate VAScanner's published policy of treating every patched method as vulnerable. \new{
Because VAScanner returns an unranked set, we compute MAP and MRR as macro precision and macro recall respectively~\cite{manning2008introduction,sokolova2009systematic}.
The development dataset includes 96 single-VM VFCs with 1,874 edited methods and 88 multi-VM VFCs with 2,400 edited methods, while the holdout dataset contains 16 single-VM and 14 multi-VM VFCs, with 157 and 297 edited methods, respectively.
}
\end{enumerate}

\tool substantially outperforms all prompt-based baselines and Codex. 
As shown in Table~\ref{tab:eval_gptoss},  the CVE-only baseline performs poorly across all metrics on both single-VM and multi-VM settings,
which \new{indicates that the} CVE description alone provides insufficient information for VM identification. 
Adding VFC context yields a substantial improvement (MAP 0.06 $\rightarrow$ 0.57).
Interestingly, augmenting CVE+VFC with web search degrades performance.
Specifically, in the single-VM setting, the MAP drops slightly from 0.56 to 0.54. We attribute this to noise introduced by retrieved content, which dilutes focused reasoning over the actual code context. This suggests that external textual evidence cannot be compared with domain knowledge analysis.

\tool outperforms the CVE + VFC baseline by 0.29 in MAP and 0.25 in MRR, indicating the benefit of reconstructed code context and structured guidance in improving VM identification.
\new{For example, in CVE-2025-53743~\cite{CVE-2025-53743}, the LLM correctly infers \textit{unencrypted credential storage} from CVE and VFC information but fails to identify the affected constructors and accessors whose types changed from \texttt{String} to \texttt{Secret} in Listing~\ref{lst:fix_2025} (e.g., \texttt{getApplitoolsApiKey()} and \texttt{setApplitoolsApiKey()})~\cite{CVE-2025-53743-fix}. This case indicates that semantic reasoning and string-level matching alone are insufficient, while code-level structural information is essential for accurate VM identification.}

\begin{listing}[hbtp]
\centering
\includegraphics[width=\linewidth]{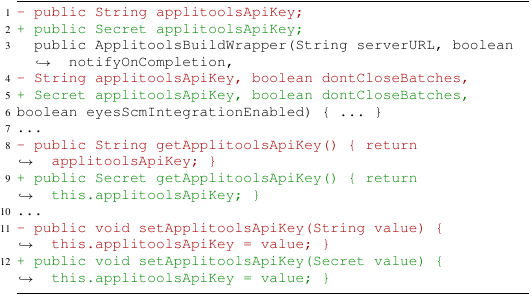}
\caption{Fix commit of CVE-2025-53743~\cite{CVE-2025-53743-fix}: \texttt{String}-to-\texttt{Secret} type changes for credential storage.}
\label{lst:fix_2025}
\end{listing}

\tool outperforms the Codex coding agent 
on every metric. The gap widens substantially in the multi-API setting (MAP 0.81 vs. 0.60), where the candidate space is larger and long-context reasoning becomes harder. This indicates that generic code-agent workflows do not scale to VM identification without task-specific decomposition.

\new{\tool uses 2.44M input and 31K output tokens, with an average execution time of 21.6 seconds. While CVE+VFC+Websearch and Codex consume more tokens than \tool, the CVE (149K tokens, 3.5s) and VFC (1.01M tokens, 5.4s) baselines are less costly but achieve substantially lower accuracy.}

\finding[finding:baseline-comparison]{\tool outperforms all prompt baselines and the code agent. The CVE baseline produces the lowest MAP and MRR. 
Enabling web search can introduce noise or exceed the context window, further downgrading the performance.}

\subsection{\tool's Sensitivity to Analysis Steps}

\begin{table}[t]
\caption{\new{Ablation study of \tool (mean $\pm$ standard deviation across four runs)}}
\vspace{-0.6em}
\label{tab:ablation-mean-sd}
\centering
\newcommand{\ms}[2]{#1$_{\pm #2}$}
\scriptsize
\setlength{\tabcolsep}{2.4pt}
\begin{tabular}{@{}l|cccccc@{}}
\hline
\textbf{Config.} & \textbf{MAP} & \textbf{MRR} & \textbf{R@1} & \textbf{R@5} & \textbf{R@10} & \textbf{R@50} \\
\hline
VMS\textsc{pot} & \ms{\textbf{.86}}{.01} & \ms{.88}{.01} & \ms{\textbf{155.5}}{1.7} & \ms{323.5}{4.7} & \ms{384.3}{12.1} & \ms{430.0}{48.2} \\
w/o V1 & \ms{.85}{.02} & \ms{.87}{.01} & \ms{152.8}{3.9} & \ms{322.5}{3.7} & \ms{385.0}{12.0} & \ms{\textbf{436.3}}{36.9} \\
w/o V2 & \ms{.84}{.02} & \ms{.86}{.02} & \ms{149.0}{5.0} & \ms{324.5}{4.4} & \ms{\textbf{392.0}}{5.8} & \ms{432.8}{17.7} \\
w/o V3 & \ms{.83}{.01} & \ms{.87}{.00} & \ms{150.5}{1.0} & \ms{320.5}{14.2} & \ms{376.8}{19.8} & \ms{420.0}{21.6} \\
\makecell[l]{Medium\\[-3pt]reasoning} & \ms{.85}{.02} & \ms{\textbf{.89}}{.02} & \ms{155.3}{3.2} & \ms{\textbf{325.5}}{9.1} & \ms{382.3}{17.3} & \ms{430.8}{46.1} \\
\makecell[l]{Low\\[-3pt]reasoning} & \ms{.82}{.01} & \ms{.88}{.01} & \ms{155.3}{2.4} & \ms{312.3}{8.5} & \ms{351.3}{10.1} & \ms{379.3}{34.8} \\
\hline
\end{tabular}
\end{table}

\new{To investigate the effectiveness of each component in our proposed framework,  we further conducted an ablation study focusing on two key aspects:}
\begin{itemize}
    \item  Analysis Steps: We removed Step 1 (V1), Step 2 (V2), and Step 3 (V3) from the system prompt instructions to evaluate the contribution of each analysis stage.
    \item We adjusted the model's ``reasoning level'' to \textit{Low} (V4) and \textit{Medium} (V5) settings to examine the impact of reasoning depth compared to the default setting. %
\end{itemize}
\new{We repeated each experiment four times and report the run-to-run variability in Table~\ref{tab:ablation-mean-sd}. We also disabled prompt caching for the same reason, ensuring that cached responses do not obscure the effects of individual ablation components.}

As shown in Table~\ref{tab:ablation-mean-sd}, 
\new{the default configuration of \tool achieves the best MAP (0.86) and an MRR of 0.88, slightly below Medium reasoning (0.89). Removing any analysis step lowers ranking quality. MAP drops by 0.01 without Step 1, 0.02 without Step 2, and 0.03 without Step 3, and MRR drops in all three cases. However, coverage does not drop uniformly. Removing Step 2 raises R@5, R@10, and R@50 over the default, and removing Step 1 raises R@10 and R@50 while slightly lowering R@5. In contrast, removing Step 3 also lowers R@5, R@10, and R@50 (320.5, 376.8, and 420.0 vs. 323.5, 384.3, and 430.0). These results indicate that the analysis steps mainly improve ranking quality rather than uniformly improving every metric.}

\new{For the reasoning level, the Low setting (V4) yields the lowest MAP (0.82) and the lowest R@5, R@10, and R@50 across all configurations. Medium reasoning (V5) stays close to High reasoning, with slightly higher MRR (0.89), R@5, and R@50.}
\new{These results suggest that deeper reasoning generally improves VM ranking quality, as MAP falls from High to Medium to Low reasoning.}

\finding[finding:ablation]{\new{The results reveal a ranking-coverage trade-off. The full prompt achieves the best overall ranking quality, while removing Step 1 or 2 can improve recall at larger cutoffs (R@10 and R@50).}}

\subsection{\tool's Sensitivity Across Different Models}

\begin{table}[t]
\caption{\new{Effectiveness comparison of different LLMs for VM identification.}}
\vspace{-0.6em}
\label{tab:eval_model}
\centering
\footnotesize
\setlength{\tabcolsep}{1.5pt}
\resizebox{\columnwidth}{!}{%
\begin{tabular}{l|l|c|ccccccc}
\toprule
\textbf{Model} & \textbf{Dataset} & \textbf{Suc}
& \textbf{MAP} & \textbf{MRR}
& \textbf{R@1} & \textbf{R@5}
& \textbf{R@10} & \textbf{R@50}
& \textbf{Time(s)} \\
\midrule
\multirow{2}{*}{GPT-oss-120b}
& Dev. & 182 & .86 & .89 & .25 & .51 & .59 & .61 & 21.6 \\
& Hd. & 30 & .91 & .93 & .45 & \textbf{.97} & \textbf{.98} & \textbf{.98} & 18.3 \\
\midrule
\multirow{2}{*}{GPT-5.1}
& Dev. & \textbf{184} & .87 & .91 & \textbf{.26} & .53 & .63 & .73 & 66.3 \\
& Hd. & 30 & .90 & .93 & .47 & .90 & .91 & .91 & 35.4 \\
\midrule
\multirow{2}{*}{Claude-4.5}
& Dev. & 183 & .86 & .90 & .25 & .53 & .63 & .70 & 20.2 \\
& Hd. & 30 & .91 & \textbf{.95} & \textbf{.48} & .91 & .91 & .91 & 21.5 \\
\midrule
\multirow{2}{*}{Gemini-3.1}
& Dev. & \textbf{184} & \textbf{.90} & \textbf{.92} & \textbf{.26} & \textbf{.56} & \textbf{.65} & \textbf{.75} & \textbf{15.8} \\
& Hd. & 30 & \textbf{.92} & \textbf{.95} & \textbf{.48} & .90 & .97 & .97 & \textbf{13.1} \\
\bottomrule
\end{tabular}%
}
\vspace{-0.6em}
\end{table}

\new{By default, \tool uses \gptsmall. To assess this choice, we compare it with three off-the-shelf LLMs (\gptfive, \claude, and \gemininew) while keeping the rest of the pipeline unchanged. Table~\ref{tab:eval_model} reports the results.}

\new{On the development dataset, all four models achieve comparable ranking quality, with MAP between 0.86 and 0.90 and MRR between 0.89 and 0.92. \gemininew performs best on both metrics, and \gptsmall trails it by only 0.04 in MAP and 0.03 in MRR. The models are also close at the top of the ranking, with R@1 between 25\% and 26\%. The main gap appears in R@K as K increases.  \gemininew, \gptfive, and \claude continue to identify VMs beyond the top 10, reaching R@50 of 75\%, 73\%, and 70\%, respectively, whereas \gptsmall gains little after R@10 (from 59\% to 61\%), which suggests that it returns shorter ranked lists.}

\subsubsection{FP in Single-VM Identification} \lx{Across the 96 single-VM cases, all four LLMs fail on CVE-2025-22232, whose ground-truth VM is the newly added \texttt{SpringVaultClientConfiguration.\allowbreak sessionManager()} (Listing~\ref{lst:fix_code}), a configuration method that overrides the default session manager at runtime. Instead, \tool with \gptsmall, \gptfive, and \claude returns \texttt{LifecycleAwareSessionManager} and \texttt{SimpleSessionManager} (the classes named in the CVE description), while \gemininew returns none. The failure mode is that LLMs assume a vulnerability is fixed by modifying the vulnerable implementation and cannot infer that an \emph{override} supersedes it.}

\begin{listing}[hbtp]
\centering
\includegraphics[width=\linewidth]{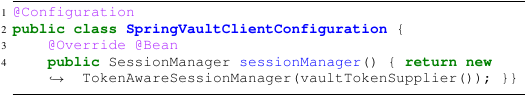}
\caption{Vulnerability fix with method override}
\label{lst:fix_code}
\end{listing}

\finding[finding: model-generalization]{\tool generalizes across open- and closed-source LLMs. It mitigates hallucination in open-source models via structured context, while preserving closed-source models' robustness without overloading their context window.}

\new{\textbf{Data Leakage.} To assess whether the results are driven by memorization of known CVE fixes, we evaluate all four models on the holdout dataset, which contains CVEs disclosed after their knowledge cutoffs. All four models maintain high MAP and MRR, with MAP rising by $+0.02$ to $+0.05$ relative to the development dataset for every model. The higher scores on the holdout dataset can be primarily attributed to fewer VMs per fix (1.9 versus 3.4).}
\new{The failure case CVE-2026-49845~\cite{CVE-2026-49845} also suggests that models rely on the provided context rather than memorized fixes. The description explicitly mentions \texttt{quoteString()}, which also appears in the removed code. However, this simple string conversion method is not a VM. Models ranked it highly based on its prominence in the description and patch, resulting in incorrect predictions. }

\textbf{Cost Analysis.} As shown in Fig.~\ref{fig:token}, \gptsmall runs locally without API costs and has a comparable execution time to \claude (21.6 versus 20.2 seconds on average). Although closed-source models offer small ranking gains on the development dataset, these gains come at a cost of \$10.8--\$19.7. Among them, \gemininew is the most cost-effective: it achieves the best ranking quality and the shortest execution time (15.8 seconds on average). \gptfive and \claude also improve recall but incur substantially higher costs. Overall, \gptsmall offers a favorable balance of ranking quality, efficiency, and cost.

\begin{figure}
    \centering
    \includegraphics[width=\linewidth]{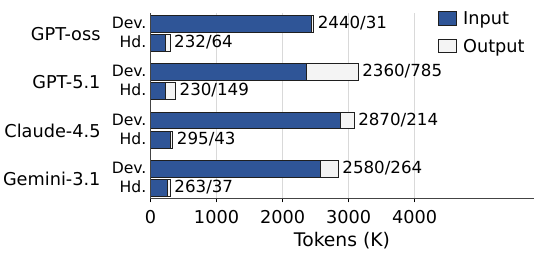}
    \vspace{-1.5em}
    \caption{Input and output token usage across different LLMs}
    \label{fig:token}
\end{figure}

\finding[finding:failure-cost]{Among all configurations, \tool with \gptsmall offers the best cost-efficiency, running locally with zero API cost and achieving a runtime comparable to \claude and \gptfive.}

\section{Threats to Validity}
\noindent\textit{Threats to Internal Validity.}
First, identifying vulnerable methods requires human judgment and may introduce labeling subjectivity. We mitigate this threat through independent dual annotation and third-author adjudication, achieving substantial inter-annotator agreement.
Second, the evaluation results may be affected by prompt design. 
To assess this effect, we conducted an ablation study by removing individual analysis steps. \new{The full prompt achieves the best MAP and MRR across four runs, while removing Step 1 or Step 2 reduces MAP by at most 0.02 but improves coverage at larger cutoffs $k$ (R@10 and R@50). The ranking priorities are derived from aggregate findings on the development set (\findingsref{finding:cve-description-gap}{finding:vfc-cochanges}). We evaluate the unchanged prompt on an independent holdout dataset that was not used to derive these priorities.}

Third, prior exposure to CVE descriptions or fix commits during pre-training may affect LLM performance. Although such exposure cannot be ruled out, \new{our newly constructed VM dataset requires identifying specific vulnerability-bearing methods, beyond recalling known CVE information.} Moreover, \new{we evaluate on 30 holdout CVE entries disclosed after the evaluated models' training cutoffs (Section~\ref{sec:dataset}). \tool achieves comparable or higher MAP and MRR on the holdout than on the development set.}

\noindent\textit{Threats to Construct Validity.} \new{Our comparison with prior tools relies on proxies: VAScanner's all-patched policy is reproduced from its paper, and Wu et al.'s tool~\cite{wu2024LLMapi} could not be obtained. Both also define VMs differently from us, so Table~\ref{tab:eval_gptoss} reflects their labeling policies rather than their implementations.}

\noindent\textit{Threats to External Validity.}
Our evaluation focuses on Java projects, which may limit generalizability to other programming languages. However, our implementation uses Tree-Sitter~\cite{treesitter2024} for AST parsing and GumTree~\cite{DBLP:conf/icse/FalleriM24} for AST differencing, both of which support multiple languages, making it feasible to extend to languages such as Python, JavaScript, and Go with moderate engineering effort.
Our dataset may also not fully represent the diversity of real-world vulnerabilities. To improve coverage and balance, future work will expand the dataset using additional sources, such as NVD and GitHub Security Advisories.

\new{Additionally, our evaluation uses specific LLM versions (\gptsmall, \gptfive, \claude, and \gemininew), and results may vary with model updates. } To improve reproducibility, we include the open-source model \gptsmall, allowing replication without relying solely on proprietary APIs.
\new{\tool requires a CVE-linked VFC, which is available for 83\% of crawled entries (Section~\ref{sec:data}); CVEs with unlinked fixes are out of scope unless recovered using related VFC-identification techniques. \tool also performs less effectively on the seven entries whose VFCs modify more than 10 near-identical VMs. Potential remedies, include chunking candidate ranking and deduplicating similar method signatures, left to future work.}

\section{Related Work}
\subsection{\new{Vulnerable Method Identification}}

Various approaches ~\cite{BigVul,wu2023understanding,wu2024LLMapi, nikitopoulos2021crossvul, chen2023diversevul, zhou2019devign, eclipsesteady, vasanner, dunlap2024pairing, chakraborty2021deep} were proposed to identify vulnerable methods in third-party libraries with known vulnerabilities. 
These approaches either rely on manual inspection~\cite{zhou2019devign} or classify all changed functions in VFCs as vulnerable~\cite{BigVul,nikitopoulos2021crossvul, wu2023understanding, wu2024LLMapi, vasanner}. For example, Devign~\cite{zhou2019devign} manually labels the vulnerable function dataset in C/C++ and uses graph neural networks (GNNs) over control-flow graphs (CFGs) to model program semantics. BigVul~\cite{BigVul} and Diversevul~\cite{chen2023diversevul} label all modified functions in VFCs as vulnerable to construct their dataset.
\new{These datasets assume that every function modified in a VFC is vulnerable. This assumption over-approximates, as over 85\% of modified methods are not actually vulnerable, and such labeling propagates false positives into any dataset or model built on it. These works also focus on C/C++, whereas our study targets the Java ecosystem.}

More recently, Wu et al.~\cite{wu2024LLMapi} leverage LLMs to infer vulnerable functions from CVE descriptions and code repositories, but their approach suffers from low precision due to semantic misalignment between natural language text and source code.
\new{VFArch\={e}~\cite{zhang2025vfarche} leverages the patch to locate candidate functions; it broadens the candidate scope through program analysis, and then ranks them by pairwise LLM comparison against an expanded CVE description. In contrast, VMSpot treats the patch transformation itself as evidence. It reasons over each edited method’s pre-fix and post-fix implementations in relation to the CVE intent and the surrounding patch context.}
By combining CVE semantics with VFC code context through LLMs, our approach complements existing VM identification techniques for Java third-party libraries.

 \subsection{Vulnerability Fix \new{Commit} Collection}

\lx{VFC identification has evolved from keyword-based crawling~\cite{nikitopoulos2021crossvul, BigVul, bhandari2021cvefixes} to learning-based linking of advisories to commits~\cite{dunlap2024vfcfinder, nguyen2023vffinder, sabetta2018practical, sawadogo2022sspcatcher, shen2023patchmatch, zhou2023colefunda, nguyen2023multi, zhou2023ccbert}. For example, PatchScout~\cite{tan2021patchscout} and VCMatch~\cite{shen2023patchmatch} correlate security advisories with commits using metadata features such as code semantics and structure, while VulFixMiner~\cite{VulFixMiner} fine-tunes CodeBERT~\cite{codebert} to retrieve unreported fixes on Java and Python projects. More recent approaches link advisories to patches through hybrid retrieval and re-ranking (PatchFinder~\cite{PatchFinder}), language and AST models (VFCFinder~\cite{dunlap2024vfcfinder}, VFFinder~\cite{nguyen2023vffinder}), and LLM-based context synthesis (CoLeFunDa~\cite{zhou2023colefunda}). }
\new{For example, VFFinder~\cite{nguyen2023vffinder} trains a GNN on annotated ASTs of C/C++ commits to classify whether a commit is a VFC.} 
By backfilling missing patch links, these methods make fix commits broadly available, which our analysis builds on.
\new{\tool assumes the VFC is known, and uses AST differencing to reconstruct method-level changes, after which the LLM aligns these changes with the CVE intent using the evidence signals derived from our empirical study to identify which edited methods are vulnerable.}

\subsection{Software Vulnerability Detection} 

Many tools~\cite{dependencychecker, eclipsesteady, vasanner, zhao2023software, hin2022linevd, li2021sysevr, zhou2019devign, fu2022linevul, steenhoek2024dataflow,zhang2022} are proposed for identifying vulnerabilities in Apps using Libs with known vulnerabilities.  
Software composition analysis (SCA) tools flag potential vulnerabilities primarily through static analysis of vulnerable API usage by predefined rules~\cite{dependencychecker, findsecbugs,sonarqube,kruger2017cognicrypt,rahaman2019cryptoguard, eclipsesteady, vasanner}. 
For instance, Eclipse Steady~\cite{eclipsesteady} combines static and dynamic analysis to determine the reachability from the root cause of the vulnerable API to the application invocation place, and it reports the detected vulnerable APIs for found matches.  Kang et al. \cite{kang2022test} generate security tests to demonstrate data-flow from untrusted inputs to the vulnerable APIs.
\lx{Deep learning-based detectors~\cite{fu2022linevul, ivdetect, li2018vuldeepecker, muvuldeepecker, steenhoek2024dataflow, coca, li2021sysevr} learn vulnerability patterns from code representations, e.g., RNNs over source code (IVDetect~\cite{ivdetect}), CodeBERT with self-attention (LineVul~\cite{fu2022linevul}), and dataflow-augmented GNNs (DeepDFA~\cite{steenhoek2024dataflow}).}
Our approach could help identify vulnerable functions and complement the downstream application vulnerability-detection process.

\section{Conclusion}

\new{In this paper, we made two contributions to reduce false positives in VM identification. We built a manually labeled dataset of \totalAPI VMs from \projectnum CVE entries and found that only 15\% of the methods edited in VFCs are truly vulnerable. We also proposed \tool, an LLM-based framework that reconstructs method-level entities from the VFC and ranks them conditioned on the CVE description. It achieves \map MAP on single-VM cases and \mapMulti on multi-VM cases, and 0.91 MAP on a temporal holdout of 30 CVE entries disclosed after the evaluated LLMs' training cutoffs, while the open-source \gptsmall performs comparably to closed-source models at zero API cost and comparable runtime.}

\section*{Acknowledgment}
\new{We thank the anonymous reviewers for their constructive feedback, which helped us improve the paper.}

\bibliographystyle{IEEEtran}
\bibliography{reference}

\end{document}